\documentclass[sigconf,nonacm,balance=false]{acmart}
\setcopyright{none}
\usepackage{booktabs}
\usepackage{tikz}
\newcommand{\name}{Hepha~OS}
\begin{document}
\setlength{\dbltextfloatsep}{10pt plus 1pt minus 2pt}
\setlength{\textfloatsep}{10pt plus 1pt minus 2pt}

\title[Hepha OS]{Hepha OS: Towards Generative IoT Operating Systems by Automatically Synthesizing Verified System Specifications}

\author{Tong Sun$^{1}$, Haotian Zhong$^{1}$, Renjie Li$^{1}$, Ang Li$^{1}$, Borui Li$^{2}$, Yi Gao$^{1}$, Wei Dong$^{1}$}
\affiliation{
  \institution{$^{1}$The State Key Laboratory of
Blockchain and Data Security, Zhejiang University\\
$^{2}$School of Computer Science and Engineering, Southeast University
}
  \streetaddress{}
  \city{}
  \state{}
  \country{}
  \postcode{}
}
\email{{tongsun, zhonght, lirj, 22521199, gaoyi, dongw}@zju.edu.cn, libr@seu.edu.cn}

\begin{abstract}
The Internet of Things (IoT) operating system (OS) ecosystem is fragmented.
A capability missing from one OS may already exist in another, yet adding it
often requires reconstructing a mechanism that spans OS-specific state,
control paths, and lifecycle operations.
We present \textbf{\name{}}, a system that generates missing IoT OS
capabilities from high-level requirements.
Its \emph{obligation-guided mechanism completion} distinguishes functionality
already provided by the target OS from code that can serve as a building
block, and completes the missing mechanism while resolving dependencies
introduced by each design choice.
\name{} then applies \emph{design-preserving global specification linking}
to translate the design into coordinated function specifications,
reconciling interfaces, shared state, ownership, lifecycles, and build
dependencies across the repository.
We evaluate \name{} on four tasks across TF-M, NuttX, RT-Thread, and OP-TEE.
Under GPT-5.4, \name{} achieves 100\% function accuracy on the three
donor-backed tasks and realizes multithreading in OP-TEE with two targeted
pieces of architectural knowledge. Our work is available at \url{https://gitee.com/emnets/HephaOS}.

\end{abstract}
\maketitle
\pagestyle{plain}

\section{Introduction}
IoT operating systems (OSes) are optimized for particular devices and
deployment scenarios, leaving their capabilities fragmented across the
ecosystem.
For example, NuttX provides sporadic scheduling that RT-Thread lacks,
while RT-Thread provides a device framework absent from TF-M.
Applications cannot simply migrate because they depend on their current
OS through APIs, drivers, platforms, and security assumptions.
Developers must therefore re-engineer the missing capability inside the
target OS, even when a mature implementation exists elsewhere.

OS specialization systems such as OSKit~\cite{ford1997flux} and
Unikraft~\cite{kuenzer2021unikraft} reduce this cost by composing
pre-engineered components through predefined interfaces.
Many IoT OS capabilities, however, are distributed mechanisms intertwined
with kernel state, control paths, synchronization, and lifecycle management.
Repository-level approaches such as CodePlan~\cite{genos_codeplan2023}
can plan dependent edits across files.
For a missing OS capability, developers must first determine which
parts of the required behavior the target already provides.

One way to constrain code generation is to ask developers to write
structured specifications first, as in SysSpec~\cite{liu2026sharpen}.
In our TF-M task, the I/O manager alone requires 415 lines of
specifications for 149 lines of generated code.
Extending the mechanism to the I2C framework brings the total to
950 lines of manually written specifications, $2.48\times$ the size
of the resulting code (383 lines).

A natural alternative is to extract function specifications from the
donor OS.
For example, SpecGen~\cite{ma2025specgen} recovers a plausible contract for
RT-Thread's \texttt{rt\_device\_find()}.
The function searches the device list by name and returns the matching handle or
\texttt{NULL}.
The contract leaves open how TF-M should organize the registry, who
initializes it, and how registration and lookup agree on the object layout.

\begin{figure*}[t]
  \centering
  \includegraphics[width=\textwidth]{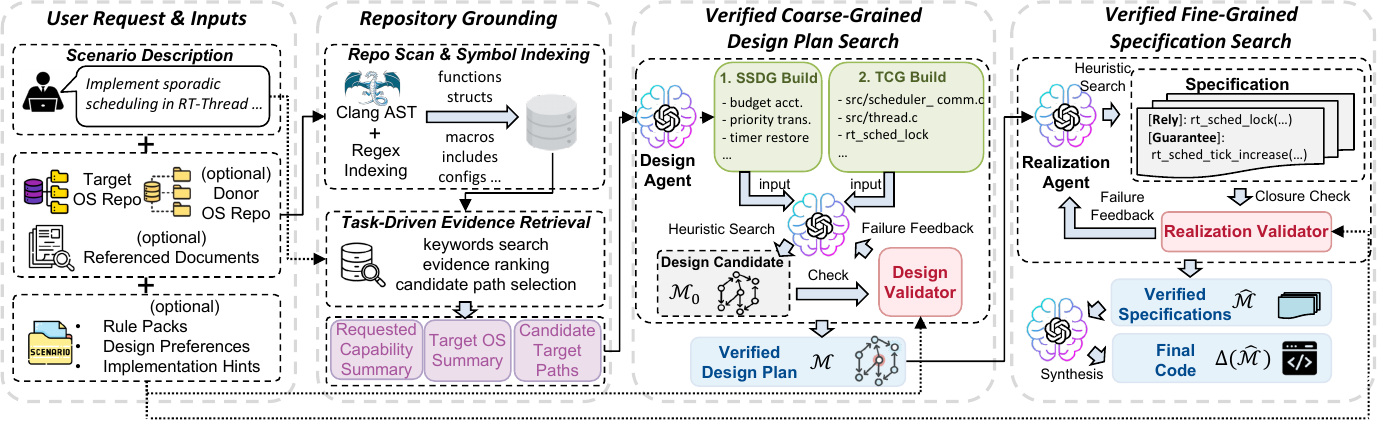}
  \vspace{-1em}
  \caption{Overview of \name{}. The design agent reconstructs a target-native
  mechanism. The realization agent lowers the design into linked function
  specifications and code. Failed checks guide repair at both stages.}
  \Description{A capability request and a target OS repository, together
  with optional donor evidence, feed repository indexing, design search,
  and specification linking. Validators return feedback to both agents.}
  \vspace{-1em}
  \label{fig:workflow}
\end{figure*}

Our basic idea is to extend automation from code generation to mechanism
design.
The developer provides the target OS repository and a structured intent
specifying the desired behavior, preservation constraints, and scope.
A donor implementation, when available, provides additional evidence.
\name{} constructs a target-native design plan and lowers it into
repository-consistent function specifications and code.
Realizing this idea raises two challenges.

\addvspace{\smallskipamount}
\noindent\textbf{How can a missing OS mechanism be reconstructed when the
target OS provides only partial or non-equivalent support?}
Consider sporadic scheduling in RT-Thread.
A sporadic server executes at high priority for a reserved budget in
each replenishment period.
In our experiments, direct generation with GPT-5.4 mistakes ordinary
time-slice accounting for sporadic-budget support, causing the plan to
omit an independent execution budget.
Since downstream specifications follow the design, this mistake
propagates into the generated code.

\name{} introduces \emph{obligation-guided mechanism completion}.
Our key insight is to separate semantic coverage from realization choice.
RT-Thread's tick path provides a suitable integration point even though
it accounts only for the ordinary time slice.
\name{} adapts this path to maintain the independent budget.
It must then determine how budget exhaustion changes a thread's priority.

\addvspace{\smallskipamount}
\noindent\textbf{How can a global mechanism be lowered into function
specifications without losing cross-function dependencies?}
Suppose a thread exhausts its budget while the scheduler is locked.
If demotion is deferred, the tick path must record a pending priority
change and the scheduler-unlock path must eventually apply it.
Independently generated specifications can omit this handoff even when
each function is locally consistent.

\name{} introduces \emph{design-preserving global specification linking}.
It traces each design responsibility to the functions that realize it,
then links their specifications against one another and the target
repository.
In this example, budget accounting and scheduler unlocking must agree
on where the pending change is recorded and who owns that state.

We implement \name{} as an 8.5\,KLoC Python prototype and evaluate it
across four IoT OSes and four large language models (LLMs).
Under GPT-5.4, \name{} generates all 13 functions required for sporadic
scheduling, while SpecGen+SysSpec correctly generates only the enable
and disable functions.
Across the four tasks, \name{} reduces the recorded developer refinement
time by $20.4\times$ relative to SpecGen+SysSpec.

Beyond generation accuracy, the generated mechanisms deliver concrete
system benefits.
The generated driver framework enables direct reuse of four RT-Thread
I2C drivers inside TF-M.
In NuttX, the generated lwIP stack improves throughput by 12--29\%
while reducing the network-stack footprint by about 400\,KB.
In RT-Thread, the sporadic scheduler reserves 50 ticks of execution
for a previously starved task in each 200-tick period.
In OP-TEE, the generated runtime enables four threads to execute
concurrently within a trusted application.

\section{Design}
\label{sec:design}
As shown in Figure~\ref{fig:workflow}, \name{} first determines
\emph{what mechanism should exist} and then \emph{how it can be
realized consistently in the target repository}.
LLMs propose candidate decompositions and alignments.
Validators check these proposals against repository evidence.
Developers review unresolved design choices and the final patch.

\subsection{Obligation-Guided Mechanism Completion}
\textit{Recovering semantic responsibilities.}
An \emph{obligation} specifies a behavior or dependency that the target
mechanism must satisfy.
Given the task requirements and available donor evidence, an LLM
constructs a \emph{source semantic dependency graph} (SSDG).
Each node records a responsibility and its obligations.
\name{} follows the state each responsibility reads or writes, the
control paths that trigger it, and the lifecycle operations that
initialize, restore, or release persistent state.
An edge connects two responsibilities when one relies on state or a
guarantee established by the other.

For example, the execution-budget responsibility in NuttX requires
maintaining a budget distinct from the ordinary time slice,
decrementing it only during the high-priority phase, saturating it at
zero, and signaling budget exhaustion.
The SSDG preserves these semantics without copying NuttX's function
decomposition.

\textit{Aligning responsibilities with target capabilities.}
\name{} uses Clang AST analysis and textual scanning to index the target
repository.
For each SSDG obligation, it retrieves candidate providers, state,
and execution hooks to construct a \emph{target capability graph} (TCG).
Each proposed binding must cite concrete paths and symbols.
\name{} rejects bindings whose signatures, visibility, execution contexts,
or repository relations contradict the index.

Coverage is \emph{present}, \emph{partial}, or \emph{missing} when
target providers discharge all, some, or none of a responsibility's
obligations, respectively.
In RT-Thread, \texttt{rt\_sched\_tick\_increase()} updates
\texttt{remaining\_tick}, the ordinary round-robin time slice.
Budget accounting is thus \emph{missing}, yet \name{} can
\emph{adapt} the tick path.
It \emph{reuses} scheduler atomicity and \emph{emulates} deferred
demotion using lock state, priority updates, and the unlock path.
If no combination suffices, it \emph{synthesizes} a provider.

\textit{Completing the mechanism.}
For a candidate set $S$ of mechanisms, \name{} expands the obligations to
\[
  O(S)=O_0\cup\mathrm{Pre}(S)\cup\mathrm{Derived}(S),
\]
where $O_0$ contains the original requirements, $\mathrm{Pre}(S)$
captures prerequisites, and $\mathrm{Derived}(S)$ captures dependencies
induced by the choices in $S$.
Choosing deferred demotion, for example, requires the unlock path
to apply a pending priority change.
A bounded search explores alternative providers for unmet obligations,
rejects conflicts, and reports any unresolved obligations.
The resulting \emph{migration design graph} (MDG) records each
responsibility, its coverage, the selected action, and the target state
and execution paths on which it depends.

\subsection{Design-Preserving Global \mbox{Specification Linking}}
\textit{Preserving the design.}
One responsibility may span several functions and files, while one
function may realize parts of several responsibilities.
\name{} traces each MDG obligation to its function specifications and
each dependency to a producer--consumer relation.
In our example, the tick handler writes the pending demotion and the
unlock path reads it from the same field in the thread state.

\begin{figure*}[t]
  \centering
  \includegraphics[width=\textwidth]{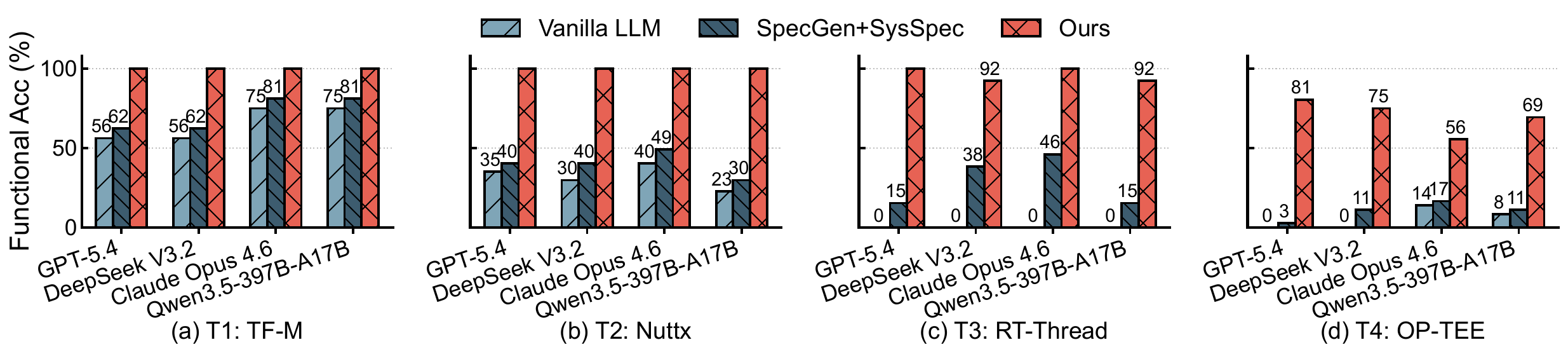}
  \vspace{-1em}
  \caption{Function generation across four IoT OSes and four LLMs.
  T1--T3 report function accuracy. T4 reports credited function roles
  before adding expert knowledge and includes partial matches.}
  \Description{The three bars in each group show Vanilla LLM,
  SpecGen+SysSpec, and Hepha OS. Hepha OS attains 100 percent on TF-M
  and NuttX for all four models and 92 to 100 percent on RT-Thread.
  OP-TEE role coverage ranges from 56 to 81 percent.}
  \vspace{-1em}
  \label{fig:accuracy}
\end{figure*}

\textit{Linking the specifications.}
The linker binds each required entity to one admissible repository or
generated provider.
It then checks that consumers agree with the provider's signature,
type, field placement, ownership, and visibility.
For example, a specification requiring
\texttt{rt\_timer\_start(timer, remainder)} conflicts with RT-Thread's
one-argument interface \texttt{rt\_timer\_start(timer)}.
Once a new helper's signature is fixed, the linker propagates it
to every dependent specification.

\textit{Progressive repository closure.}
\name{} materializes provisional artifacts in an isolated target tree
and re-indexes their declarations, definitions, fields, and calls.
It checks interfaces, declared dependencies, resource lifecycles,
ownership, and build integration, then compiles and tests the patch.
Failures trigger repair and relinking.
Here, \emph{verified} means that the realization passes these checks.
They do not prove functional correctness.

\section{Evaluation}
\label{sec:eval}
\subsection{Experimental Setup}
\textbf{Tasks.}
We study four capability-generation tasks.
T1 and T2 use RT-Thread as the donor for trusted I2C driver management
in TF-M and lwIP integration in NuttX, respectively.
T3 uses NuttX as the donor to generate sporadic scheduling in RT-Thread.
T4 generates multithreading support within an OP-TEE Trusted Application
(TA) without a complete donor implementation~\cite{optee-faq,optee-core-threads}.
The tasks span 8--33 files and 13--57 functions.

\textbf{Models and baselines.}
We evaluate \name{} with GPT-5.4, DeepSeek V3.2, Claude Opus 4.6, and
Qwen3.5-397B-A17B.
\emph{Vanilla LLM} directly prompts the model to generate patches from
the repositories.
\emph{SpecGen+SysSpec} uses SpecGen~\cite{ma2025specgen} to extract
function-level specifications and SysSpec~\cite{liu2026sharpen} to
guide code generation.
We assess generated functions through task-specific tests and developer
inspection against reference contracts covering expected behavior, state
transitions, and interactions with the target OS.

\subsection{Overall Generation Accuracy}
Figure~\ref{fig:accuracy} compares \name{} with the two baselines.
\name{} achieves 100\% function accuracy on TF-M and NuttX across all
four models.
Under GPT-5.4, Vanilla LLM correctly generates 9/16 functions on
TF-M and 20/57 on NuttX. SpecGen+SysSpec raises these counts to
10/16 and 23/57, respectively.
In TF-M, the six additional functions realized by \name{} cover
registration, close, bus lookup, locking, receive, and transfer.
In NuttX, the 34 additional functions span the network driver, Ethernet
integration, packet backend, initialization, and kernel adapter.

On RT-Thread, Vanilla LLM with GPT-5.4 correctly generates none of
the 13 functions, while SpecGen+SysSpec recovers two.
The remaining 11 functions require coordinating thread state, budget
accounting, priority transitions, restoration, and integration into
kernel paths.
\name{} correctly generates all 13 functions with GPT-5.4 and Claude
Opus 4.6, and 12/13 with each of the other two models.

\subsection{From Local Closure to Global Closure}
We next ask whether local consistency translates into global closure.
\emph{Local closure} checks each function's symbol mappings, providers,
ownership, and fields.
\emph{Global closure} checks providers, ownership, integration hooks,
and target-only helpers across the repository.

\begin{table}[t]
  \caption{Local and global closure rates (\%) under GPT-5.4.}
  \vspace{-1em}
  \label{tab:closure}
  \centering
  \small
  \setlength{\tabcolsep}{2pt}
  \renewcommand{\arraystretch}{1.22}
  \begin{tabular*}{\columnwidth}{@{\extracolsep{\fill}}lrrrrrr@{}}
    \toprule
    & \multicolumn{2}{c}{Vanilla LLM}
    & \multicolumn{2}{c}{SpecGen+SysSpec}
    & \multicolumn{2}{c}{\name{}} \\
    \cmidrule(lr){2-3}\cmidrule(lr){4-5}\cmidrule(lr){6-7}
    Target OS & Local & Global & Local & Global & Local & Global \\
    \midrule
    TF-M      &  0 & 0 & 100 &  0 & 100 & 100 \\
    NuttX     &  0 & 0 &  11 & 66 & 100 & 100 \\
    RT-Thread & 15 & 0 &  54 &  0 & 100 & 100 \\
    OP-TEE    &  0 & 0 &  56 & 42 & 100 & 100 \\
    \bottomrule
  \end{tabular*}
  \vspace{-1em}
\end{table}

Table~\ref{tab:closure} shows why the distinction matters.
On TF-M, SpecGen+SysSpec reaches 100\% local closure, yet global closure
remains zero because the generated functions disagree on definition
ownership and provider bindings.
On RT-Thread, it raises local closure from 15\% to 54\%, but still
fails to connect the scheduler and thread-management paths.
\name{} achieves global closure on all four tasks under GPT-5.4.

\textit{Repository-level coding agents.}
In a separate evaluation, Codex~\cite{openai-codex} with DeepSeek V4.1
Flash achieves 13/13 on all three metrics for sporadic scheduling.
On NuttX, Codex with GPT-5.4 passes 32/35 local closure checks and
0/35 global closure checks.
The patch compiles, but targeted host probes show that its RAW transmit
socket lacks the required device binding and that
\texttt{nuttx\_linkoutput()} passes a destination address rejected by
the backend.
The inputs and scoring protocols differ from those in
Figure~\ref{fig:accuracy} and Table~\ref{tab:closure}, precluding
a direct comparison.

\subsection{Capability Boundary of \name{}}
On the donor-free OP-TEE task, \name{} achieves global closure with
GPT-5.4 but receives credit for only 29/36 function roles, including
partial matches. The remaining gaps concern user-mode context management.

We provide two targeted pieces of architectural knowledge.
Initially, GPT-5.4 overwrites \texttt{regs->sp\_el0} when saving the
TA's thread pointer.
Specifying that \texttt{TPIDR\_EL0} holds persistent TA state saved
through \texttt{regs->tpidr\_el0} raises coverage to 34/36.
GPT-5.4 still invents a \texttt{vfp} field in the thread object.
Specifying that user-mode VFP state follows OP-TEE's existing
architecture-specific context path raises coverage to 36/36.

\subsection{Productivity Improvement}
\begin{table}[t]
  \caption{Developer refinement time in hours.}
  \vspace{-1em}
  \label{tab:time}
  \centering
  \small
  \renewcommand{\arraystretch}{1.15}
  \begin{tabular*}{\columnwidth}{@{\extracolsep{\fill}}lrrrrr@{}}
    \toprule
    Workflow & T1 & T2 & T3 & T4 & Total \\
    \midrule
    SpecGen+SysSpec & 16.8 & 41.0 & 38.4 & 44.9 & 141.1 \\
    \name{}         &  1.0 &  2.9 &  1.2 &  1.8 &   6.9 \\
    \bottomrule
  \end{tabular*}
  \vspace{-1em}
\end{table}

Two experienced OS developers refined the outputs of SpecGen+SysSpec
and \name{} to meet the same task-specific acceptance criteria.
Table~\ref{tab:time} shows that \name{} reduces total developer
refinement time from 141.1 to 6.9 hours, a $20.4\times$ reduction.

Consider lwIP integration in NuttX (T2).
Given a 90-line description and RT-Thread as the donor, \name{}
generates 2,736 lines of specifications and 1,396 lines of C code
across seven modules.
For example, \name{} retains NuttX's Ethernet driver and routes
received frames directly from \texttt{sim\_netdriver} to lwIP,
bypassing packet sockets.
Refining the full integration takes 41.0 hours with SpecGen+SysSpec
and 2.9 hours with \name{}.

\subsection{System Benefits}
\textit{Trusted driver management in TF-M.}
On the Nordic nRF5340 DK, the generated framework enables four
RT-Thread I2C drivers to run inside the trusted execution environment
(TEE) without manual porting. Sampling-rate overhead ranges from
0\% for the MPL3115A2 barometer to 7.1\% for the MMA845X accelerometer.

\textit{Multithreading in OP-TEE.}
On a Raspberry Pi 3B, \name{} enables a TA to use the
\texttt{pthread} library inside the TEE.
In our evaluation, the TA creates four threads, switches their
contexts, and executes them concurrently.

\begin{figure}[!b]
  \centering
  \includegraphics[width=\columnwidth]{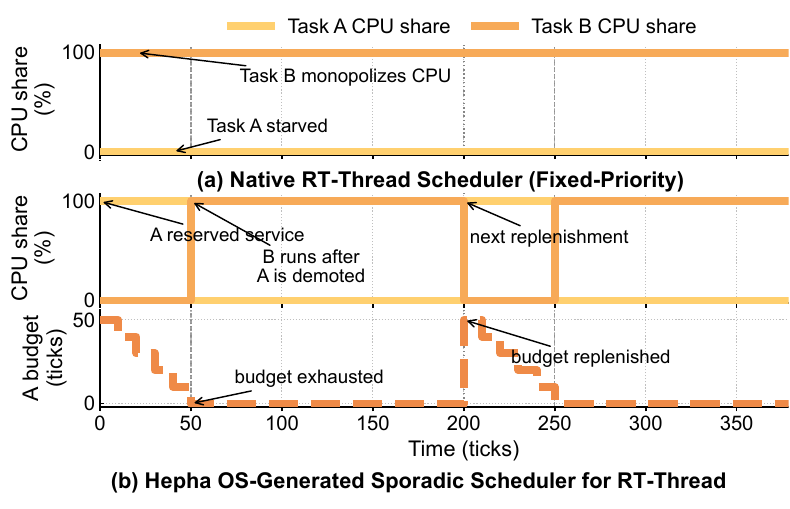}
  \vspace{-1em}
  \caption{CPU time in RT-Thread with (a) the native scheduler
  and (b) the sporadic scheduler generated by \name{}.}
  \Description{Under fixed priorities B runs continuously and A
  starves. With sporadic scheduling A runs for the first 50 ticks
  and B runs for the next 150. The budget is replenished at tick 200
  and the pattern repeats.}
  \label{fig:sporadic}
  \vspace{-1em}
\end{figure}

\textit{Sporadic scheduling in RT-Thread.}
\mbox{Figure~\ref{fig:sporadic}(a)} shows that under fixed-priority
scheduling in QEMU, task B monopolizes the CPU and task A starves.
\mbox{Figure~\ref{fig:sporadic}(b)} shows how the generated sporadic
scheduler restores service to A. Task A runs at high priority until
it exhausts its 50-tick budget. The scheduler then demotes A,
allowing B to run. At tick 200, A's budget is replenished and
A resumes high-priority execution.

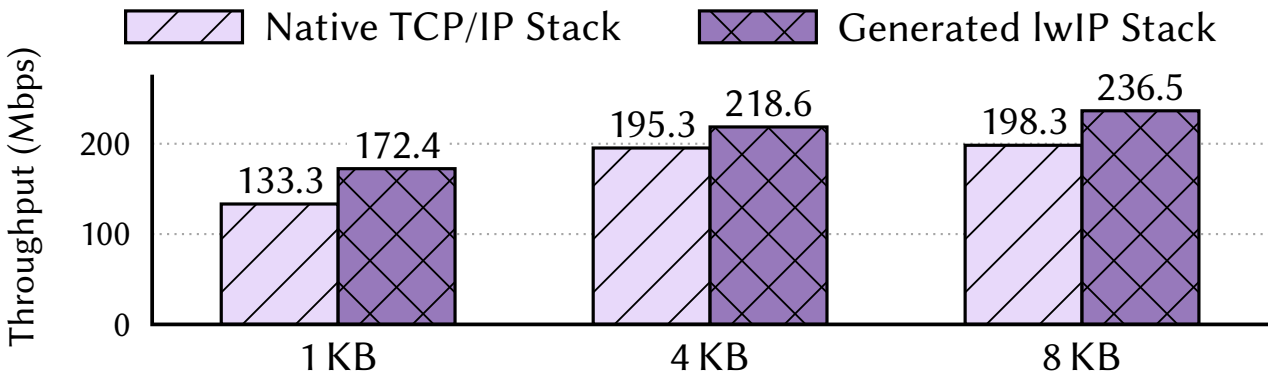
\begin{figure}[!t]
  \centering
  % Measured throughput from the NuttX simulator (T2), in Mbps.
% Columns below are message size, native stack, and generated lwIP.
\begin{tikzpicture}[x=1pt,y=1pt, font=\sffamily\small,
    every node/.style={inner sep=0pt,outer sep=0pt}]
  \definecolor{nativefill}{HTML}{E8D9FA}
  \definecolor{lwipfill}{HTML}{9779BB}
  % A single hatch denotes the native stack, a double hatch denotes lwIP.
  \newcommand{\plotbar}[4]{%
    \begin{scope}[shift={(#1,#2)}]
      \fill[#4] (0,0) rectangle (22,#3);
      \begin{scope}
        \clip (0,0) rectangle (22,#3);
        \foreach \y in {-24,-14,...,46} {
          \draw[line width=.35pt] (0,\y) -- (22,{\y+22});
          \ifnum\series=2
            \draw[line width=.35pt] (22,\y) -- (0,{\y+22});
          \fi
        }
      \end{scope}
      \draw[line width=.6pt] (0,0) rectangle (22,#3);
    \end{scope}}
  \def\series{1}
  \plotbar{23}{63}{6}{nativefill}
  \node[anchor=west] at (49,66) {Native TCP/IP Stack};
  \def\series{2}
  \plotbar{131}{63}{6}{lwipfill}
  \node[anchor=west] at (157,66) {Generated lwIP Stack};
  \node[rotate=90, font=\sffamily\footnotesize] at (4,34) {Throughput (Mbps)};
  \foreach \tick in {0,100,200} {
    \draw[gray!70,densely dotted] (28,{10+.17*\tick}) -- (238,{10+.17*\tick});
    \node[anchor=east,font=\sffamily\footnotesize] at (24,{10+.17*\tick}) {\tick};
  }
  \foreach \size/\native/\generated [count=\idx from 0] in
      {1/133.3/172.4,4/195.3/218.6,8/198.3/236.5} {
    \pgfmathsetmacro{\midpoint}{63+70*\idx}
    \def\series{1}
    \plotbar{\midpoint-22}{10}{.17*\native}{nativefill}
    \def\series{2}
    \plotbar{\midpoint}{10}{.17*\generated}{lwipfill}
    \node[anchor=south,fill=white,inner xsep=1pt] at
      ({\midpoint-11},{12+.17*\native}) {\native};
    \node[anchor=south,fill=white,inner xsep=1pt] at
      ({\midpoint+11},{12+.17*\generated}) {\generated};
    \node at (\midpoint,4) {\size\,KB};
  }
  \draw[line width=.7pt] (28,57) -- (28,10) -- (238,10);
\end{tikzpicture}
  \caption{NuttX throughput with the native stack and lwIP.}
  \Description{For 1, 4, and 8 KB messages, the native stack reaches
  133.3, 195.3, and 198.3 Mbps. The generated lwIP stack reaches
  172.4, 218.6, and 236.5 Mbps, respectively.}
  \label{fig:lwip}
\end{figure}

\textit{Network throughput in NuttX.}
\mbox{Figure~\ref{fig:lwip}} compares the
generated lwIP stack with NuttX's native uIP-derived stack on the
simulator. Throughput improves by 12--29\% across 1, 4, and 8\,KB
messages. The network-stack footprint also decreases by about 400\,KB.

\section{Discussion}
\textbf{What do the checks establish?}
The original checker rejects 89 of 90 inconsistencies injected into
mechanism declarations. It accepts one inconsistent plan because
a subset of the selected mechanisms satisfies the requirements.
Checking the full set rejects all 90 cases in an offline replay.
This experiment leaves open how often the model omits an obligation.

In the Codex-generated lwIP port, the transmit call matches the
backend's signature but passes an address it rejects. Detecting such
value-dependent errors requires targeted tests.

\textbf{Continuous evolution.}
A natural next step is to trace repository changes back to the MDG
and regenerate only the affected specifications and code.

\section{Conclusion}
This paper presents \name{}, which generates missing IoT OS
capabilities by reconstructing target-native mechanisms and globally
linking function specifications. Under GPT-5.4, \name{} achieves
100\% function accuracy on the three donor-backed tasks.

\bibliographystyle{ACM-Reference-Format}
\bibliography{references}
\end{document}